\documentclass[conference]{IEEEtran}
\IEEEoverridecommandlockouts
\usepackage{booktabs}
\usepackage{multirow}
\usepackage{xspace}
\usepackage{makecell}

\usepackage{xcolor}
\usepackage{color}
\usepackage[table]{xcolor}
\usepackage{array}
\usepackage[linesnumbered,ruled,vlined]{algorithm2e}
\usepackage[labelfont=bf,labelsep=period]{caption}
\renewcommand{\figurename}{Fig.}
\newcolumntype{L}[1]{>{\raggedright\arraybackslash}p{#1}}
\newcolumntype{C}[1]{>{\centering\arraybackslash}p{#1}}
\usepackage{siunitx}    % 用于对齐数字和百分比
\usepackage{threeparttable} % 可选，用于添加脚注

\usepackage{tikz}
\usetikzlibrary{shapes.geometric, arrows.meta, positioning, calc, shadows, decorations.pathreplacing}

\definecolor{mygrey}{gray}{0.9}  % 定义灰色背景

\usepackage{caption}
\usepackage{cite}
\usepackage{amsmath,amssymb,amsfonts}
\usepackage{algorithmic}
\usepackage{graphicx}
\usepackage{textcomp}
\def\BibTeX{{\rm B\kern-.05em{\sc i\kern-.025em b}\kern-.08em
    T\kern-.1667em\lower.7ex\hbox{E}\kern-.125emX}}
\begin{document}

\title{ROOT: Trajectory-Guided RTL Optimization via Imitation Learning from Synthesis-Selected Rewriting}

\author{
\IEEEauthorblockN{
Kexin Chen\IEEEauthorrefmark{1},
Yi Liu\IEEEauthorrefmark{2},
Dongsheng Zuo\IEEEauthorrefmark{2},
Xuhang Wang\IEEEauthorrefmark{3},
Qiang Xu\IEEEauthorrefmark{2},
and Gang Chen\IEEEauthorrefmark{1}\thanks{Gang Chen is the corresponding author.}
}

\IEEEauthorblockA{\IEEEauthorrefmark{1}
\textit{Nanjing University of Aeronautics and Astronautics}, Nanjing, China \\
\{chenkexin0430, gangchensh\}@nuaa.edu.cn}

\IEEEauthorblockA{\IEEEauthorrefmark{2}
\textit{The Chinese University of Hong Kong}, Hong Kong SAR, China \\
\{yliu22, dszuo, qxu\}@cse.cuhk.edu.hk}

\IEEEauthorblockA{\IEEEauthorrefmark{3}
\textit{Shanghai Jiao Tong University}, Shanghai, China \\
wangxuhang@sjtu.edu.cn}
}

\maketitle

\begin{abstract}
E-graph-based equality saturation has become a standard approach for RTL optimization by expanding the RTL design space via equivalence-preserving rewrites. However, performance estimation remains challenging, as static cost models are inaccurate while synthesis-based evaluation is expensive. In contrast, recent LLM-based RTL optimization methods directly generate optimized designs but still struggle to ensure correctness and performance. To address this limitation, we propose ROOT, a synthesis-guided rewrite trajectory learning framework for RTL optimization. ROOT reframes RTL optimization as a trajectory prediction problem, where high-quality rewrite sequences are extracted from the e-graph saturation process under synthesis feedback supervision and treated as expert demonstrations. These trajectories are used to learn reusable optimization policies that generalize to unseen RTL designs. We encode the recovered trajectories into position-aware RTL graph representations and train a heterogeneous graph neural network (HGNN) to predict node-level rewrite actions via a progressive multi-stage imitation learning scheme. At inference time, ROOT directly generates optimization trajectories without e-graph search or synthesis evaluation, and produces optimized RTL by executing predicted trajectories while preserving equivalence. Experiments on RTL benchmarks show that ROOT reduces end-to-end optimization runtime by over 90\% over conventional e-graph-based workflows, while achieving quality-of-results (QoR) comparable to the best designs found under a bounded e-graph search budget.
\end{abstract}

\begin{IEEEkeywords}
RTL optimization, trajectory extraction, imitation learning, logical synthesis, HGNN
\end{IEEEkeywords}

\section{Introduction}

Utilizing e-graphs combined with equality saturation has become a common approach for RTL rewriting and design-space exploration~\cite{coward2024rover,chen2024syn}. The key advantage of this framework lies in its compact representation: an e-graph can encode exponentially many functionally equivalent expressions within a polynomial-size structure composed of equivalence classes~\cite{willsey2021egg}. Within this representation, rewrite rules are applied to all matching subgraphs without requiring an explicit transformation order~\cite{coward2023automating}. By preserving all discovered equivalent expressions within the e-graph rather than committing to a single rewrite path, equality saturation avoids early greedy decisions and enables broader exploration of equivalent circuit structures~\cite{coward2024constraint}. Despite these advantages, applying e-graph-based rewriting in practical hardware design flows remains expensive. Equality saturation does not directly provide a deterministic optimization path. Instead, it generates and maintains a large space of equivalent candidates, which are often evaluated using downstream synthesis tools to identify high-quality implementations~\cite{zhang2025aspen}. This iterative search and evaluation process becomes increasingly costly as the rewrite space grows. Moreover, standard equality saturation lacks explicit QoR-aware guidance during rewrite exploration. Rewrite rules are applied according to syntactic matches rather than synthesis effectiveness, causing many explored transformations to yield little or no improvement in post-synthesis QoR. As a result, downstream synthesis must often serve as an expensive evaluation oracle for selecting high-quality designs from a large rewrite space. However, the optimization decisions reflected in these synthesis-guided selections remain tied to individual instances and are not distilled into a reusable policy for optimizing new RTL designs.

To overcome these limitations and improve the efficiency of RTL optimization, recent studies have increasingly explored the use of large language models (LLMs), leveraging their strong capabilities in code generation and reasoning. RTLRewriter~\cite{yao2024rtlrewriter} introduces a retrieval-augmented, synthesis-in-the-loop framework that iteratively refines Verilog code through model-guided transformations. SymRTLO~\cite{wang2025symrtlo} incorporates symbolic reasoning and AST-level transformation templates to better constrain LLM-generated edits, while ASPEN~\cite{zhang2025aspen} combines LLM agents with e-graph rewriting by generating and selecting design-specific rewrite rules. These studies demonstrate the potential of LLM-based RTL optimization. However, this paradigm introduces a new challenge: open-ended code generation makes it difficult to consistently guarantee the functional correctness and synthesizability of generated RTL designs, particularly for complex hardware modules~\cite{liu2024rtlcoder,liu2025deeprtl,liu2025deeprtl2,thakur2024verigen}. As shown in Table~\ref{tab:verification_results}, each method generates 25 RTL variants per design, all formally verified in Yosys~\cite{wolf2013yosys}. Unlike e-graph-based rewriting, modifications introduced by LLMs may alter both design structure and circuit behavior, causing some generated variants to fail equivalence checking. As a result, none of the evaluated LLM-based optimization methods achieves a 100\% equivalence verification pass rate across the benchmark designs. This necessitates additional simulation, synthesis, and formal verification, introducing substantial overhead and limiting optimization efficiency.

To address these limitations, we propose ROOT, a synthesis-guided optimal trajectory learning framework for RTL optimization. Rather than using synthesis solely as an evaluation oracle for candidate selection, ROOT leverages synthesis feedback to recover optimization trajectories from high-quality designs discovered within the e-graph equivalence space. By tracing synthesis-selected implementations back to the original RTL through the explanation mechanism provided by \texttt{egg}~\cite{willsey2021egg}, ROOT extracts rewrite sequences that capture effective optimization decisions and converts them into reusable optimization knowledge. ROOT then adopts a progressive multi-stage imitation learning strategy to learn optimization policies from synthesis-validated trajectories. In contrast to open-ended LLM-based RTL generation, ROOT learns optimization policies from equivalence-preserving rewrite trajectories, enabling targeted optimization while maintaining functional correctness. Once trained, the learned policy can be reused across different RTL designs, efficiently constructing optimization trajectories for previously unseen inputs and applying the predicted rewrite sequences to generate optimized RTL implementations. As a result, ROOT functions as an end-to-end and fully automated RTL optimizer that converts synthesis-guided optimization experience into a reusable optimization policy. Experimental results show that ROOT substantially improves optimization efficiency while maintaining the quality of the optimized RTL designs, significantly reducing the dependence on large-scale equivalence-space exploration and iterative synthesis-based evaluation.

The main contributions are summarized as follows:

\begin{itemize}

\item We propose ROOT, a synthesis-guided rewrite trajectory learning framework for RTL optimization. By comparing original RTL designs with synthesis-optimized implementations, ROOT extracts optimization trajectories and transforms synthesis-guided optimization experience into reusable learning supervision.

\item We propose a progressive rewrite policy inheritance framework for trajectory imitation learning. ROOT decomposes policy learning into three stages, allowing rewrite knowledge to be progressively inherited and refined throughout training. This strategy stabilizes trajectory learning and enables effective acquisition of synthesis-guided rewrite policies.

\item Experimental results demonstrate that ROOT generates RTL designs whose area-delay product (ADP) remains consistently close to, and in some cases slightly improves upon, the best implementations found among 20 synthesized e-graph variants, while reducing end-to-end optimization runtime by more than 90\%.

\end{itemize}

\begin{table}
\caption{Functional equivalence comparison of RTL rewriting methods. ``Pass'' indicates the number of variants passing equivalence checking, ``Rate'' the proportion of successful rewrites, and ``Time'' the rewriting duration.}
\label{tab:verification_results}
\begin{tabular}{l c c c }
\toprule
\multirow{2}{*}{Design} & \multicolumn{1}{c}{GPT-5} & \multicolumn{1}{c}{Claude-4} & \multicolumn{1}{c}{E-graph Rewrite} \\
\cmidrule(lr){2-2} \cmidrule(lr){3-3} \cmidrule(lr){4-4}
 & Pass Rate Time & Pass Rate Time &Pass Rate Time \\
\midrule
Adder16 & 22 (88\%) 28.51s & 21 (84\%) 25.39s & 25 (100\%) 13.54s \\
Shifter8 & 19 (76\%) 26.88s & 18 (72\%) 38.57s & 25 (100\%) 15.51s \\
Mult16 & 21 (84\%) 35.78s & 22 (88\%) 22.35s & 25 (100\%) 12.77s \\
Sub64 & 17 (68\%) 33.76s & 19 (76\%) 47.72s & 25 (100\%) 15.69s \\
\bottomrule
\end{tabular}
\end{table}

\begin{figure}[!t]
\centering
\includegraphics[width=1\linewidth]{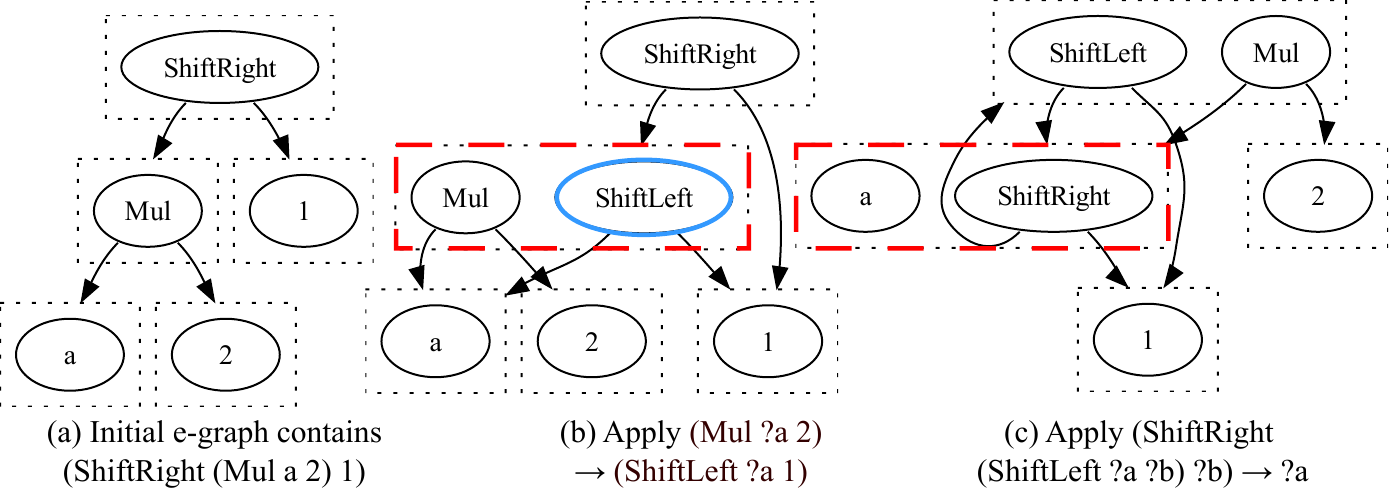}
\caption{E-graph rewriting until equality saturation. Dashed boxes indicate equivalence classes. Blue nodes are newly added terms, red dashed boxes denote modified e-classes. Equality saturation progressively merges rewrite trajectories and expression nodes into shared e-classes.}
\label{fig_egg}
\end{figure}

\section{Background}

\subsection{E-Graphs and Equality Saturation}

An e-graph is a compact data structure for representing equivalence relations over symbolic expressions through equality saturation~\cite{nelson1980techniques,willsey2021egg,tate2009equality,joshi2002denali}. It consists of equivalence classes (\emph{e-classes}) and expression nodes (\emph{e-nodes}), where semantically equivalent expressions are recursively merged into shared structures. This representation enables exponentially many equivalent rewrites to be stored using polynomial space. For RTL rewriting, designs are first translated into prefix-expression representations, where rewrite rules define equivalence transformations over symbolic expressions. During equality saturation, rules are repeatedly applied to expand the e-graph while preserving all discovered equivalent forms. Instead of replacing expressions, rewritten subgraphs are merged into existing e-classes, enabling broad exploration of equivalent RTL implementations without greedy rewrite ordering. Fig.~\ref{fig_egg} illustrates this process. Fig.~\ref{fig_egg}a shows the initial expression $(a\times2)\gg1$. In Fig.~\ref{fig_egg}b, the rewrite $a\times2 \rightarrow a\ll1$ captures the equivalence between multiplication and left shift. In Fig.~\ref{fig_egg}c, the rule $(a\ll1)\gg1\rightarrow a$ merges existing e-classes without introducing new e-nodes. Eventually, $(a\times2)\gg1$ is simplified to $a$, and the e-graph reaches saturation.

While equality saturation effectively represents a large space of equivalent RTL implementations, the resulting optimization process is not explicitly represented as an ordered sequence of rewrite decisions. Recovering such rewrite trajectories is therefore essential for learning reusable optimization policies.

\subsection{Imitation Learning}

Imitation learning (IL) learns decision policies from expert demonstrations by modeling state-action relationships in sequential decision processes. Unlike reinforcement learning, which relies on online exploration and reward feedback, IL learns directly from offline trajectories. Prior learning-based EDA methods have applied reinforcement learning and graph-based models to logic synthesis and circuit optimization~\cite{hosny2020drills,haj2020autophase}, demonstrating the potential of data-driven optimization for complex design-space exploration. However, these methods often require repeated exploration or costly evaluation during training, whereas IL can leverage offline demonstrations for problems with expensive evaluation procedures. 

In RTL rewriting, synthesis-validated rewrite trajectories naturally serve as expert demonstrations, where each trajectory records a sequence of rewrite decisions that transforms an original RTL design toward a higher-quality implementation. However, rewrite trajectory learning is more challenging than conventional action prediction because each optimization step requires reasoning over structured RTL graphs while modeling rewrite locations, rewrite rules, and the effects of earlier transformations on subsequent decisions. These characteristics motivate specialized trajectory representations and learning strategies for RTL rewrite optimization.

\begin{figure*}[!t]
  \centering
  \includegraphics[width=1\linewidth]{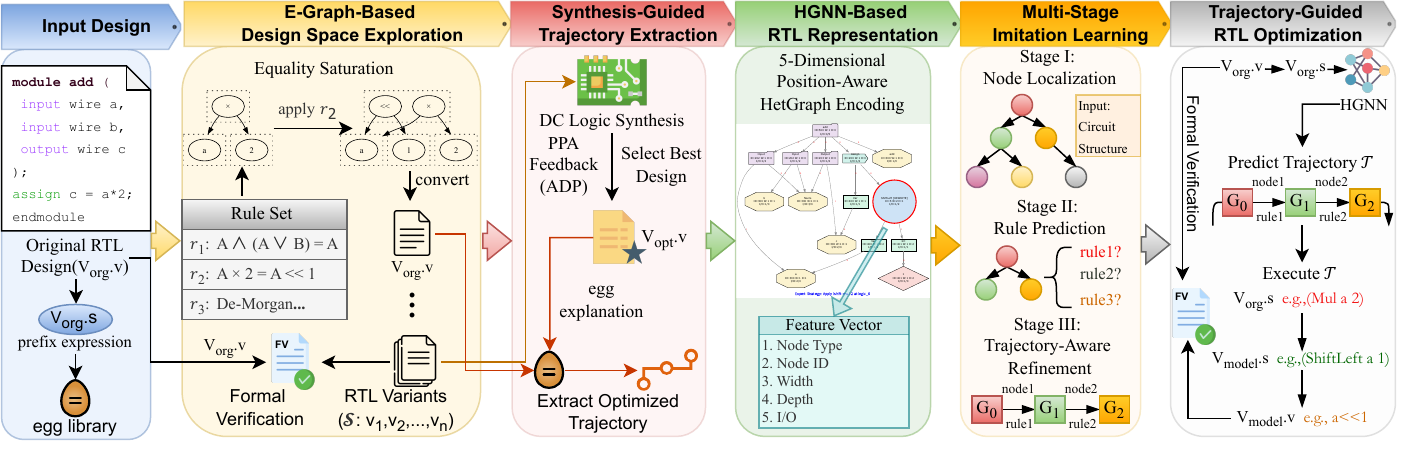}
  \caption{Overview of ROOT. Synthesis-selected rewrite trajectories are extracted through e-graph equality saturation and synthesis feedback, encoded as heterogeneous graphs, and learned via progressive imitation learning. During deployment, the trained HGNN predicts rewrite trajectories for unseen RTL designs without exhaustive equality-saturation search, and applies the resulting rewrite sequence to generate optimized RTL implementations.}
  \label{fig_framework}\vspace{-14pt}
\end{figure*}

\begin{table}[!t]
\centering
\caption{Some representative rewrite rules.}
\label{tab_3}

\resizebox{\linewidth}{!}{
\begin{tabular}{c|L{7cm}|L{4.0cm}}
\hline
\textbf{Category} & \textbf{Rewrite Rule} & \textbf{Algebraic Identity} \\ 
\hline

\multirow{3}{*}{\makecell{Logical}} 
& (And ?a (Or ?a ?b)) → ?a 
& $A \land (A \lor B) = A$ \\
& (Or ?a (Not ?a)) → true 
& $A \lor \neg A = \text{true}$ \\
& (Not (Not ?a)) → ?a 
& $\neg(\neg A) = A$ \\
\hline

\multirow{4}{*}{\makecell{Arithmetic}} 
& (Add ?a ?a) → (Mul ?a 2) 
& $A + A = 2 \times A$ \\

& (Mul (Add ?a ?b) ?c) → (Add (Mul ?a ?c) (Mul ?b ?c))
& $(A + B)\times C = A\times C + B\times C$ \\

& (Mod ?a 1) → 0
&  $A \bmod 1 = 0$ \\
\hline

\multirow{3}{*}{\makecell{Bitwise}} 
& (BitOr ?a (BitAnd ?a ?b)) → ?a 
& $A \mid (A \& B) = A$ \\
& (BitXor (BitXor ?a ?b) ?b) → ?a 
& $(A \oplus B) \oplus B = A$ \\
& (BitAnd ?a (BitNot ?a)) → 0 
& $A \& \lnot A = 0$ \\
\hline

\multirow{3}{*}{\makecell{Shift}} 
& (Mul ?a (Power 2 ?b)) → (ShiftLeft ?a ?b) 
& $A \times 2^{B} = A \ll B$ \\

& (Div ?a (Power 2 ?b)) → (ShiftRight ?a ?b) 
& $A \div 2^{B} = A \gg B$ \\

& (ShiftLeft (ShiftLeft ?a ?b) ?c) → (ShiftLeft ?a (Add ?b ?c))
& $(A \ll B) \ll C = A \ll (B + C)$ \\
\hline

\multirow{3}{*}{\makecell{Boolean\\Algebra}} 
& (And ?a ?a) → ?a 
& $A \land A = A$ \\
& (Or ?a ?b) → (Or ?b ?a) 
& $A \lor B = B \lor A$ \\
& (Not (And ?a ?b)) → (Or (Not ?a) (Not ?b)) 
& $\neg(A \land B) = \neg A \lor \neg B$ \\
\hline

\end{tabular}
}
\end{table}

% \begin{table}[!t]
% \centering
% \small
% \caption{ADP comparison among original and rewritten RTL under consistent synthesis settings. ADP$_{\text{actual}}$ is post-synthesis cost. Lower values indicate better performance.}
% \label{tab_adp_compare}
% \resizebox{\linewidth}{!}{
% \begin{tabular}{ccc}
% \toprule
% Design & ADP$_{\text{actual}}$($\mu m^2 \cdot$ns) & Decision \\
% \midrule
% Original: $(A \ll B) \ll C$                  & 8449.95 & baseline \\
% Variant 1: $A \ll (B + C)$                   & 4792.60\textbf{$\downarrow$} & \textbf{preserve} \\
% Variant 2: $A * (1 \ll (B + C))$             & 5282.64\textbf{$\downarrow$} & \textbf{preserve} \\
% \bottomrule
% \end{tabular}
% }
% \end{table}

\section{Methodology}

\subsection{Overview of ROOT}

In this work, we propose ROOT, a synthesis-guided rewrite trajectory learning framework for RTL optimization. ROOT leverages synthesis feedback to recover high-quality rewrite trajectories and learns a reusable optimization policy that can be applied to previously unseen RTL designs. Figure~\ref{fig_framework} illustrates the overall workflow of ROOT. Given an RTL design $V_{\text{org}}.v$, we first convert it into a prefix-expression representation and apply e-graph-based equality saturation to explore equivalent implementations. The generated RTL variants are formally verified and evaluated using downstream logic synthesis. Based on synthesis feedback, the best-performing implementation $V_{\text{opt}}.v$ is selected according to the ADP. ROOT then utilizes the explanation mechanism provided by \texttt{egg} to recover the rewrite trajectory connecting $V_{\text{org}}.v$ and $V_{\text{opt}}.v$. These synthesis-validated trajectories are subsequently transformed into training samples for imitation learning. Using the extracted trajectories, ROOT learns a rewrite policy through a progressive multi-stage training framework. During inference, the trained policy predicts an optimization trajectory for a previously unseen RTL design. The predicted trajectory is then applied to generate the optimized RTL design $V_{\text{model}}.v$. Finally, $V_{\text{model}}.v$ is formally verified against $V_{\text{org}}.v$ to guarantee functional equivalence. In summary, ROOT reformulates RTL optimization as a rewrite trajectory prediction problem. Rather than repeatedly exploring large equivalence spaces, it learns optimization knowledge from synthesis-validated trajectories and generalizes to unseen RTL designs.

\subsection{Input Design \& E-Graph-Based Design Space Exploration}

To explore structurally diverse yet functionally equivalent RTL implementations, ROOT adopts e-graph-based equality saturation as the rewrite engine. Since \texttt{egg} operates on prefix expressions, we first translate $V_{\text{org}}.v$ into the prefix-expression representation $V_{\text{org}}.s$ while preserving the structure and semantics of the original RTL design. The resulting expressions are then converted into e-graphs for equality-saturation rewriting. To enable broad exploration of equivalent implementations, we construct a comprehensive rewrite rule set~\cite{repao_ruleset}. Table~\ref{tab_3} presents several representative examples. The rule set includes algebraic identities, compiler-inspired simplifications, and hardware-oriented arithmetic optimizations, enabling the generation of structurally distinct implementations. Representative examples include commutativity and associativity transformations, strength reduction, constant folding, Boolean simplification, and arithmetic-shift equivalence transformations. Rather than relying on manually ordered optimization passes, equality saturation applies rewrite rules across matched regions and continuously merges equivalent expressions into shared equivalence classes. This allows different rewrite rules to interact and compose automatically, substantially expanding the RTL design space while avoiding redundant exploration. During equality saturation, we preserve the rewrite state at each step and extract multiple structurally distinct RTL variants from the e-graph. Each extracted variant $\mathcal{S}=\{V_1,V_2,\dots,V_n\}$ is converted back into synthesizable Verilog and formally verified against the original RTL design to guarantee functional equivalence. The resulting variants form the basis for the synthesis-guided trajectory extraction and imitation learning stages described next.

\subsection{Synthesis-Guided Trajectory Extraction}

Although e-graph rewriting can generate a large number of functionally equivalent RTL variants, it does not indicate which rewrite paths lead to high-quality implementations after synthesis. To address this issue, ROOT uses downstream synthesis feedback to identify optimized designs and recover the corresponding rewrite trajectories. Given the set of equivalent RTL variants $\mathcal{S}={V_1,V_2,\dots,V_n}$ generated through equality saturation, we synthesize each candidate using Synopsys Design Compiler (DC) and evaluate its ADP:
\begin{equation}
\text{ADP}(RTL)
=
\text{Area}_{\text{combinational}}
\times
\text{Delay}_{\text{critical\_path}}
\label{eq:adp}
\end{equation}

The RTL variant with the lowest ADP is selected as the optimized design $V_{\text{opt}}.v$. Because logic synthesis is highly sensitive to RTL structure, functionally equivalent RTL implementations can exhibit substantially different synthesis outcomes. Consequently, synthesis feedback provides an effective criterion for identifying high-quality designs within the equivalence space. After obtaining $V_{\text{opt}}.v$, we convert both $V_{\text{org}}.v$ and $V_{\text{opt}}.v$ into prefix-expression representations, denoted as $V_{\text{org}}.s$ and $V_{\text{opt}}.s$, respectively. We then utilize the \texttt{explain\_equivalence} functionality provided by \texttt{egg} to reconstruct a valid sequence of rewrite operations applied during equality saturation and recover the corresponding optimization trajectory. When multiple valid explanations exist, we use the shortest explanation returned by \texttt{egg}:
\begin{equation}
\mathcal{T} = \left\{ 
\mathcal{G}_0
\xrightarrow[\;n_1\;]{r_1} 
\mathcal{G}_1
\xrightarrow[\;n_2\;]{r_2} 
\cdots 
\xrightarrow[\;n_k\;]{r_k} 
\mathcal{G}_k
\right\}
\label{eq:trajectory}
\end{equation}

Here, $\mathcal{G}_0$ and $\mathcal{G}_k$ denote the graph representations constructed from $V_{\text{org}}.s$ and $V_{\text{opt}}.s$, respectively. At each step, $r_i$ represents the applied rewrite rule and $n_i$ denotes the corresponding rewrite location. The resulting trajectory explicitly records how a valid sequence of rewrite decisions transforms the original RTL into a synthesis-improved implementation.

\subsection{HGNN-Based RTL Representation}

To support rewrite trajectory learning, we represent each RTL design as a heterogeneous graph that preserves both structural and semantic information from the prefix-expression representation. Compared with directly operating on e-graphs, the resulting graph preserves explicit structural locality and rewrite context that are often obscured by equivalence-class merging during equality saturation, making it more suitable for trajectory learning. Given a prefix-expression representation, we construct a position-aware heterogeneous graph
\begin{equation}
\mathcal{G}=(\mathcal{V},\mathcal{E}),
\end{equation}

% where different node types are used to distinguish operators, signals, constants, declarations, and control constructs. Directed edges are created according to the hierarchical dependencies of the expression tree. To preserve the semantics of non-commutative operations, edge attributes additionally encode operand-order information between parent and child nodes. For each node $v_i \in \mathcal{V}$, we construct a five-dimensional feature vector

% \begin{equation}
% \mathbf{x}_i =
% [\texttt{type}_i,
% \texttt{id}_i,
% \texttt{width}_i,
% \texttt{depth}_i,
% \texttt{io}_i],
% \end{equation}

% where $\texttt{type}_i$ denotes the node type, $\texttt{id}_i$ represents the node identifier, $\texttt{width}_i$ records the bit width, $\texttt{depth}_i$ denotes the structural depth within the RTL representation, and $\texttt{io}_i$ indicates whether the node corresponds to an input, output, or internal signal. Together, these features preserve both hardware semantics and structural context relevant to rewrite decisions. The resulting heterogeneous graph provides the state representation for the synthesis-guided rewrite trajectories extracted in the next stage and serves as the input to the subsequent policy-learning method.

where different node types are used to distinguish operators, signals, constants, declarations, and control constructs. Directed edges are created according to the hierarchical dependencies of the expression tree, while edge attributes encode operand-order information for non-commutative operations. Each node is represented by five features: node type, identifier category, bit width, tree depth, and I/O role, capturing both hardware semantics and structural context relevant to rewrite decisions. The resulting heterogeneous graph serves as the state representation for synthesis-guided rewrite trajectories and the input to the subsequent policy-learning method.

\subsection{Multi-Stage Imitation Learning}

Learning rewrite policies from optimization trajectories requires simultaneously reasoning about rewrite locations, rewrite rules, and trajectory progression. Directly optimizing these objectives in a single stage often leads to unstable training because the three tasks are strongly coupled. To address this issue, ROOT adopts a progressive rewrite policy inheritance strategy that decomposes trajectory learning into three consecutive stages: node localization, rule prediction, and trajectory-aware refinement. Rather than training each stage independently, the best checkpoint from the previous stage is used to initialize the next stage. This design allows rewrite knowledge acquired at earlier stages to be progressively inherited and refined, gradually transferring local structural understanding into trajectory-level optimization behavior.

\subsubsection{Stage I: Node Localization}

The first stage learns to identify valid rewrite locations in RTL graphs. Given a graph state $\mathcal{G}$ and the corresponding rewrite rule $r^{*}$, the model predicts the rewrite node
\begin{equation}
P(v \mid \mathcal{G}, r^{*}),
\end{equation}

where $v \in \mathcal{V}$ denotes a candidate graph node. Since each rewrite rule applies only to a subset of graph structures, we apply a rule-conditioned mask to remove invalid candidates before supervision. The node-localization objective is
\begin{equation}
\mathcal{L}_{node}
=
\mathrm{CE}(Z_v,v^{*}),
\end{equation}

where $Z_v$ denotes the masked node logits and $v^{*}$ is the demonstrated rewrite location. This stage establishes the structural representations for subsequent rewrite policy learning.

\subsubsection{Stage II: Rule Prediction}

Stage II is initialized from the best checkpoint of Stage I and further learns rewrite-rule prediction. Given a graph state $\mathcal{G}$, the model predicts
\begin{equation}
P(r \mid \mathcal{G}),
\end{equation}

where $r$ is selected from the complete rewrite rule set~\cite{repao_ruleset}. Because rewrite trajectories exhibit imbalanced rule frequencies, we introduce frequency-aware weighting to improve supervision on infrequent rewrite transformations. The rule-prediction loss is
\begin{equation}
\mathcal{L}_{rule}
=
w_{r^{*}}
\cdot
\mathrm{CE}(Z_r,r^{*}),
\end{equation}

where $Z_r$ denotes the rule logits and $w_{r^{*}}$ is the corresponding frequency-aware weight. To preserve the localization capability learned in Stage I, node supervision is retained:
\begin{equation}
\mathcal{L}_{stage2}
=
\lambda_r\mathcal{L}_{rule}
+
\lambda_n\mathcal{L}_{node}.
\end{equation}

In addition, we introduce a lightweight pattern-aware regularization term to encourage consistency between predicted rewrite rules and the underlying graph structure.

\subsubsection{Stage III: Trajectory-Aware Refinement}

The final stage inherits the rewrite policy learned in Stage II and introduces trajectory-level supervision. While the previous stages focus on individual rewrite actions, this stage encourages globally consistent optimization behavior across complete rewrite trajectories. Besides predicting rewrite actions, the model estimates the relative optimization progress of each graph state. To capture trajectory ordering, we introduce a ranking objective
\begin{equation}
\mathcal{L}_{traj}
=
\max
\left(
0,
m-(\phi(\mathcal{G}_j)-\phi(\mathcal{G}_i))
\right),
\end{equation}

for two states $(\mathcal{G}_i,\mathcal{G}_j)$ from the same trajectory satisfying $s_i<s_j$, where $\phi(\cdot)$ denotes the predicted trajectory-progress score. The final training objective is
\begin{equation}
\begin{aligned}
\mathcal{L}_{total} =
&\, \lambda_r \mathcal{L}_{rule}
+ \lambda_n \mathcal{L}_{node} \\
&+ \lambda_s \mathcal{L}_{step}
+ \lambda_t \mathcal{L}_{term}
+ \lambda_{traj} \mathcal{L}_{traj}.
\end{aligned}
\end{equation}

The proposed rewrite policy inheritance strategy follows the natural hierarchy of rewrite optimization, progressively transferring knowledge from node localization to rule prediction and trajectory-level refinement. This design enables stable imitation learning from synthesis-guided rewrite trajectories.

\subsection{Trajectory-Guided RTL Optimization}

Given a new RTL design $V_{\text{org}}.v$, ROOT first converts it into the prefix-expression representation $V_{\text{org}}.s$, which is encoded as a heterogeneous graph and fed into the trained policy model. The model predicts a rewrite trajectory $\mathcal{T}$ consisting of a sequence of rewrite actions, where each step specifies a target node and an applicable rewrite rule. The trajectory is then executed sequentially to transform the design. Starting from $V_{\text{org}}.s$, each rewrite updates the current RTL state, yielding an optimized intermediate representation $V_{\text{model}}.s$. Finally, the optimized prefix expression is converted back to Verilog code $V_{\text{model}}.v$. To ensure correctness, we perform formal equivalence checking between $V_{\text{model}}.v$ and $V_{\text{org}}.v$, guaranteeing that the generated optimization preserves hardware functionality.

\section{Experiments}

\subsection{Experimental Settings}

\textbf{Data.} We use a subset of DeepCircuitX~\cite{li2025deepcircuitx} as the source of original RTL designs. From these designs, we construct a trajectory dataset containing 183 rewrite trajectories and 2749 rewrite steps. Each trajectory is derived through e-graph exploration, formal equivalence checking, and downstream DC synthesis, forming a synthesis-validated optimization demonstration. These trajectories provide dense supervision for rewrite localization, rule selection, and optimization progress prediction. We split the data at the RTL-design level to prevent trajectory leakage between training and validation. \textbf{Synthesis.} We synthesize RTL variants using Synopsys Design Compiler (DC) with the SkyWater 130nm technology library~\cite{edwards2020google}. All designs are synthesized under identical constraints with a 100ns target clock period for stable and comparable evaluation. \textbf{Training and Implementation.} The dataset is split at the RTL design level, with 10\% of designs reserved for validation. No trajectories from these designs are used during training. The held-out set is selected to preserve a balanced rewrite-rule distribution and diverse combinational logic coverage. Weighted sampling is applied to mitigate rule imbalance and trajectory-length bias. The model is trained using AdamW~\cite{loshchilov2017decoupled} with a learning rate of $5\times10^{-4}$, weight decay of $10^{-3}$, and batch size 8. A ReduceLROnPlateau scheduler (factor 0.5, patience 3) is used based on validation performance. Training consists of node localization pretraining, rule prediction pretraining, and trajectory-aware refinement for 16, 16, and 48 epochs, respectively. The hidden dimension is 128, the trajectory prediction head uses 12 step buckets, teacher forcing~\cite{bengio2015scheduled} is annealed from 1.0 to 0.15, and the ranking margin is set to 0.2. Experiments are implemented in PyTorch 2.6.0 with CUDA 12.4 on a single NVIDIA GeForce RTX 3060 Laptop GPU. We evaluate node localization accuracy, rule prediction accuracy, trajectory-progress accuracy, and Top-$k$ localization accuracy. Progress accuracy measures whether each graph state is assigned to the correct trajectory-progress bucket. The Top-$k$ localization accuracy is defined as
\begin{equation}
\mathrm{Top}\text{-}k =
\frac{1}{N}
\sum_{i=1}^{N}
\mathbb{I}
\left(
v_i^{*} \in \mathrm{TopK}(\hat{\mathbf{z}}_i,k)
\right),
\label{eq:topk}
\end{equation}

where $N$ is the number of samples, $v_i^{*}$ denotes the ground-truth rewrite location, and $\hat{\mathbf{z}}_i$ is the predicted node score vector. We report Top-3, Top-5, and Top-10 accuracy.

\begin{table*}[t]
\centering
\caption{Design quality comparison across benchmark categories. For each original RTL design, the e-graph baseline is selected as the best result among 20 synthesized variants. Each row reports the category-level average over all designs in the corresponding category.}
\label{tab:optimization_quality}
\resizebox{\textwidth}{!}{
\begin{tabular}{l|l|c|cccc|cccc|c}
\toprule
\multirow{3}{*}{Source}
& \multirow{3}{*}{Category}
& \multirow{3}{*}{\makecell{Number of \\ Original Designs}}
& \multicolumn{4}{c|}{Avg. Best Design from Bounded E-Graph Search}
& \multicolumn{4}{c|}{Avg. ROOT-Optimized Design}
& \multirow{3}{*}{$\Delta$ ADP} \\
\cmidrule(lr){4-7}
\cmidrule(lr){8-11}
&
&
& Cells
& Area ($\mu m^2$)
& Delay (ns)
& ADP ($\mu m^2\!\cdot\!ns$)
& Cells
& Area ($\mu m^2$)
& Delay (ns)
& ADP ($\mu m^2\!\cdot\!ns$)
& \\
\midrule

\multirow{5}{*}{DeepCircuitX\cite{li2025deepcircuitx}}
& ALU
& 10
& 1527
& 11895.16
& 16.46
& 195794.30
& 1531
& 11886.40
& 16.46
& 195650.14
& \textbf{-0.07\%} \\

& FMA
& 10
& 4747
& 41552.35
& 30.82
& 1280643.46
& 4901
& 41831.37
& 30.35
& 1269582.04
& \textbf{-0.86\%} \\

& Shifter
& 12
& 661
& 4284.12
& 6.07
& 26004.54
& 682
& 4480.55
& 4.74
& 21273.38
& \textbf{-18.19\%} \\

& MCM
& 15
& 6709
& 48674.18
& 3.47
& 168899.41
& 6440
& 48207.48
& 3.47
& 167279.97
& \textbf{-0.96\%} \\

& MUX
& 8
& 4253
& 32314.74
& 3.47
& 112132.15
& 4530
& 33818.68
& 3.47
& 117350.83
& +4.65\% \\

\midrule

\multirow{2}{*}{Large Designs}
& FIR\_Filter
& 5
& 32315
& 296341.71
& 2.99
& 886061.71
& 32320
& 297332.82
& 2.99
& 889025.13
& +0.33\% \\

& MIPS\_CPU
& 3
& 49101
& 317216.73
& 3.50
& 1110258.56
& 49141
& 317089.11
& 3.50
& 1109811.88
& \textbf{-0.04\%} \\

\bottomrule
\end{tabular}
}
\end{table*}

\begin{table*}[t]
\centering
\caption{End-to-End Optimization Runtime Comparison between E-Graph and ROOT.}
\label{tab:Optimization Efficiency}
\resizebox{\textwidth}{!}{
\begin{tabular}{llcccccccccccccc}
\toprule
\multirow{3}{*}{Source} & \multirow{3}{*}{Benchmarks}
& \multicolumn{5}{c}{E-Graph-Based Optimization Time (s)}
& \multicolumn{6}{c}{ROOT Trajectory-Based Optimization Time (s)}
& Efficiency Improvement \\
\cmidrule(lr){3-7} \cmidrule(lr){8-13} \cmidrule(lr){14-14}
& & \makecell{$V_{\text{org}}.v \rightarrow$ \\ $V_{\text{org}}.s$}
& Rewrite
& \makecell{$V_{\text{org}}.s \rightarrow$ \\ $\mathcal{S}\{V_1, \dots, V_n\}$}

& Synthesis
& \makecell{E-Total \\ Time}
& \makecell{$V_{\text{org}}.v$ \\ $\rightarrow V_{\text{org}}.s$}

& \makecell{$V_{\text{org}}.s \rightarrow$ \\ HGNN}
& \makecell{Inference  \& \\ Trajectory}
& \makecell{$V_{\text{org}}.s \rightarrow$ \\ $V_{\text{model}}.v$}
& Synthesis
& \makecell{R-Total \\ Time}
& \makecell{vs. E-Total \\ Time}\\
\midrule
\multirow{5}{*}{\makecell{Deep-\\CircuitX\\\cite{li2025deepcircuitx}}} 
& ALU     & 1.33 & 1.92 & 19.42 & 218.72 & 241.39 & 0.35 & 10.67 & 1.03 & 0.21 & 7.54   & 19.81  & \textbf{91.80\%$\uparrow$}  \\
& FMA     & 1.12 & 1.16 & 16.50 & 675.08 & 693.86 & 0.32 & 8.64  & 0.89 & 0.20 & 18.98  & 29.04  & \textbf{95.82\%$\uparrow$} \\
& Shifter & 1.44 & 1.99 & 22.01 & 373.51 & 398.94 & 0.18 & 6.10  & 1.06 & 0.22 & 5.53   & 13.09  & \textbf{96.72\%$\uparrow$} \\
& MCM     & 1.15 & 1.49 & 22.19 & 1513.88 & 1538.72 & 0.15 & 5.67 & 1.15 & 0.21 & 32.28  & 39.44  & \textbf{97.44\%$\uparrow$}  \\
& MUX     & 0.91 & 1.35 & 16.66 & 634.48 & 653.41 & 0.15 & 6.39  & 1.47 & 0.22 & 17.68  & 25.91  & \textbf{96.03\%$\uparrow$} \\
\midrule
\multirow{2}{*}{\makecell{Large\\ Designs}}
& FIR Filter & 1.34 & 1.63 & 24.95 & 5118.77 & 5146.67 & 0.17 & 7.44 & 1.27 & 0.22 & 167.28 & 176.38 & \textbf{96.58\%$\uparrow$} \\
& MIPS\_CPU  & 1.05 & 37.27 & 50.22 & 7993.75 & 8082.28 & 0.62 & 364.87 & 16.03 & 35.24 & 316.10 & 732.86 & \textbf{90.93\%$\uparrow$} \\
\bottomrule
\end{tabular}
}
\end{table*}

\subsection{Experimental Results}
Since ROOT is trained on synthesis-guided e-graph rewrite trajectories and aims to reduce repeated e-graph search and synthesis cost, we adopt bounded e-graph optimization as the baseline. We use a 20-variant budget, which already incurs substantially higher synthesis cost than ROOT’s single-trajectory inference. Larger budgets may yield better candidates but further increase overhead that ROOT is designed to avoid, so we focus on this practical bounded setting.

\subsubsection{Optimization Quality}

We evaluate ROOT on seven benchmark categories, including two large-scale RTL design categories. For each original RTL design, we generate 20 functionally equivalent variants using e-graph rewriting and synthesize all variants with DC. The variant with the lowest ADP is used as the per-design bounded e-graph baseline. ROOT is then applied to the same original RTL designs to predict and execute a rewrite trajectory, and the resulting RTL is synthesized under the same flow for QoR evaluation. Table~\ref{tab:optimization_quality} reports category-level averages on benchmark designs that are \textbf{disjoint from both the training and validation sets}. Thus, the results evaluate ROOT's ability to generalize the learned rewrite policy to unseen RTL designs. Across all benchmark categories, ROOT produces RTL implementations with ADP values close to the bounded e-graph baselines. This phenomenon can be attributed to the fundamental difference between search-based optimization and trajectory learning. Although e-graph equality saturation explores a large equivalence space, it is inherently optimization-agnostic and does not directly incorporate downstream synthesis objectives. In contrast, by distilling optimization knowledge from synthesis-selected trajectories over diverse combinational logic structures, ROOT learns to directly predict effective optimization actions for unseen designs. This enables ROOT to generate high-quality RTL implementations in a single inference pass, often approaching the best designs obtained under bounded e-graph exploration. All RTL designs optimized by ROOT pass formal equivalence verification against their original designs and are successfully synthesized.

\subsubsection{Optimization Efficiency}

In addition to achieving high-quality RTL designs, ROOT significantly improves optimization efficiency compared to conventional e-graph-based search and synthesis. Table~\ref{tab:Optimization Efficiency} reports the end-to-end runtime of both approaches from the original RTL to the final optimized RTL on the same benchmark set used for QoR evaluation in Table~\ref{tab:optimization_quality}, which is \textbf{disjoint from both the training and validation sets}. For the e-graph-based method, we measure the complete optimization pipeline, including RTL-to-prefix conversion, equality-saturation-based rewrite generation, synthesis of 20 equivalent variants, and selection of the best-performing design. The total runtime (E-Total) is reported to capture the end-to-end computational cost of the complete e-graph optimization flow. In contrast, ROOT measures the full deployment-time pipeline, including RTL conversion, graph construction, model inference and trajectory prediction, trajectory execution, and final synthesis evaluation. This formulation replaces repeated search and multi-variant synthesis with a single forward inference followed by one synthesis pass. The results show that ROOT achieves a substantial reduction in runtime across all benchmarks. Compared with the total runtime of the e-graph pipeline, ROOT reduces optimization time by more than 90\% in all benchmarks. The higher runtime on $MIPS\_CPU$ is primarily due to its larger RTL graph and longer predicted trajectories, yet remains substantially lower than $E-Total Time$. This efficiency gain stems from the learned trajectory policy. By leveraging a pretrained model, ROOT directly predicts rewrite trajectories conditioned on the input RTL structure, eliminating the need for repeated equality-saturation search and synthesis-based evaluation of each generated variant. As a result, ROOT achieves significant improvements in RTL optimization efficiency.

\begin{table*}[t]
\centering
\caption{Performance evolution across progressive training stages. All reported metrics are averaged over the validation set and evaluated using the best checkpoint of each stage. $\Delta$ denotes the relative improvement compared with Stage I.}
\label{tab:stage_progress}
\resizebox{\textwidth}{!}{
\begin{tabular}{l|c|cc|ccc|cc}
\toprule
\multirow{2}{*}{\textbf{Stage}}
& \multicolumn{1}{c|}{Optimization}
& \multicolumn{2}{c|}{Action Prediction}
& \multicolumn{3}{c|}{Localization Retrieval}
& \multicolumn{2}{c}{Trajectory Modeling} \\
\cmidrule(lr){2-2}
\cmidrule(lr){3-4}
\cmidrule(lr){5-7}
\cmidrule(lr){8-9}
& Val Loss
& Rule Acc
& Node Acc
& Top-3
& Top-5
& Top-10
& Progress Acc
& Traj Loss \\
\midrule

Stage I: Node Localization
& \textbf{3.1983}
& 36.50\%
& 24.89\%
& 50.11\%
& 59.10\%
& 71.32\%
& 4.69\%
& 0.2342 \\

Stage II: Rule Specialization
& 4.3266
& \textbf{47.99\%}
& 23.60\%
& 47.60\%
& 55.02\%
& 68.81\%
& 5.47\%
& 0.2360 \\

Stage III: Trajectory Refinement
& 4.0736
& 34.93\%
& \textbf{44.87\%}
& \textbf{60.49\%}
& \textbf{71.32\%}
& \textbf{85.77\%}
& \textbf{40.23\%}
& \textbf{0.1219} \\

\midrule
\textbf{$\Delta$ (vs Stage I)}
& --
& +{-1.57}\%
& +20.00\%
& +10.38\%
& +12.22\%
& +14.45\%
& +35.54\%
& -0.1123 \\
\bottomrule
\end{tabular}}
\end{table*}

\begin{table*}[t]
\centering
\caption{Ablation study of major components in ROOT.} 
\label{tab:ablation}
\resizebox{\linewidth}{!}{
\begin{tabular}{lcccccccc}
\toprule
Component & Val Loss & Rule Acc & Node Acc & Top-3 & Top-5 & Top-10 & Progress Acc & Traj Loss \\
\midrule
No Policy Inheritance        & \textbf{3.8967} & 28.29\% & 41.41\% & \textbf{60.77\%} & 67.80\% & 85.44\% & 40.23\% & 0.1248 \\
No Trajectory Ranking        & 4.5203 & 42.52\% & 26.79\% & 52.46\% & 62.78\% & 75.67\% & \textbf{40.62\%} & 0.2380 \\
No Structural Mask           & 10.2476 & 28.46\% & 8.65\% & 20.48\% & 28.74\% & 36.61\% & 40.23\% & 0.1254 \\
No Pattern Regularization    & 4.1194 & 31.08\% & 35.04\% & 55.97\% & 69.70\% & 83.37\% & 40.23\% & \textbf{0.1165} \\
\rowcolor{mygrey}
ROOT (Full Model)            & 4.0736 & 34.93\% & \textbf{44.87\%} & 60.49\% & \textbf{71.32\%} & \textbf{85.77\%} & 40.23\% & 0.1219 \\
\bottomrule
\end{tabular}} \vspace{-12pt}
\end{table*}

\begin{figure}[!t]
\centering
\includegraphics[width=1\linewidth]{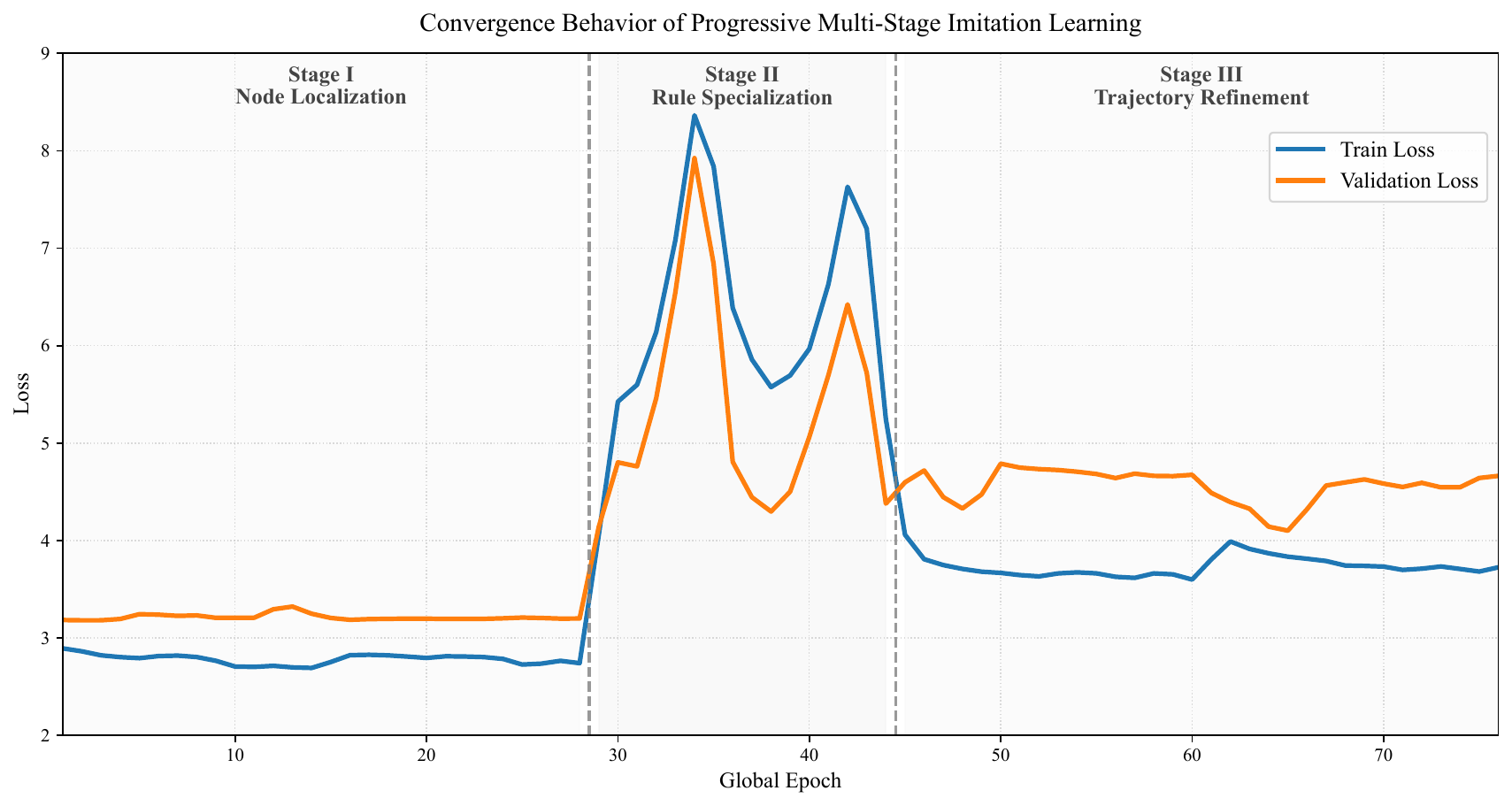}
\caption{Training convergence of the proposed progressive multi-stage imitation learning framework. Dashed vertical lines indicate transitions between the three training stages.}
\label{training}\vspace{-15pt}
\end{figure}

\subsubsection{Stage-wise Training Dynamics}

Because RTL optimization admits multiple valid rewrite trajectories, action-level accuracy measures exact imitation of the extracted demonstration rather than the only valid optimization path. We therefore evaluate ROOT using both imitation metrics and final post-synthesis QoR. Table~\ref{tab:stage_progress} reports performance across three training stages. In the first stage, the model focuses on node-level localization and learns strong structural grounding ability. In the second stage, learning shifts toward rule-level prediction, resulting in a significant improvement in Rule Accuracy to 47.99\%, while Node Accuracy slightly decreases, reflecting a trade-off between localization precision and action specialization. In the final stage, trajectory-aware refinement leads to substantial gains across global reasoning metrics. Progress Accuracy increases from 4.69\% to 40.23\%, and Top-$k$ retrieval performance improves consistently across all settings. Notably, Node Accuracy also increases to 44.87\%, indicating that trajectory-level supervision reconciles inconsistencies introduced in earlier stages. This stage further achieves the lowest trajectory loss (0.1219), demonstrating improved structural consistency in long-horizon decision making. The results show that progressively introducing localization, rule specialization, and trajectory modeling induces a hierarchical decomposition of the rewrite learning problem, spanning structural grounding, rule-level decision making, and trajectory-level optimization. Figure~\ref{training} further illustrates the training dynamics across stages. Despite changes in optimization objectives, both training and validation losses remain stable within each stage. This indicates that the proposed policy inheritance mechanism enables effective knowledge transfer and ensures stable convergence across stage transitions.

\subsubsection{Ablation Study}
We analyze the contribution of each component in ROOT, as shown in Table~\ref{tab:ablation}. Removing individual components generally reduces overall performance, despite improvements in some individual metrics. We remove each design element while keeping all other training settings unchanged. First, removing the policy inheritance mechanism leads to a performance drop, with Node Accuracy decreasing from 44.87\% to 41.41\% and Top-5 accuracy from 71.32\% to 67.80\%, demonstrating the importance of multi-stage imitation learning. Second, removing the trajectory ranking objective causes the most significant degradation in trajectory-level learning. The trajectory loss nearly doubles (0.1219 → 0.2380), while Node Accuracy drops to 26.79\% and Top-5 accuracy decreases by over 8 percentage points. Although rule prediction accuracy slightly increases, localization performance is substantially weakened, indicating that global trajectory ordering provides supervision beyond local signals. Third, removing the rule-conditioned structural mask leads to the most severe degradation, with Node Accuracy dropping to 8.65\% and Top-5 accuracy to 28.74\%, confirming its role in restricting predictions to valid graph regions and reducing ambiguity. Finally, removing pattern-aware regularization results in a moderate but consistent decline across metrics, with Node Accuracy decreasing to 35.04\% and Top-5 accuracy to 69.70\%. The results show that policy inheritance, trajectory ranking, structural masking, and pattern-aware supervision provide complementary benefits, jointly enabling robust optimization policy learning across abstraction levels.

\subsubsection{Trajectory Analysis}
\begin{figure}[!t]
  \centering
  \includegraphics[width=1\linewidth]{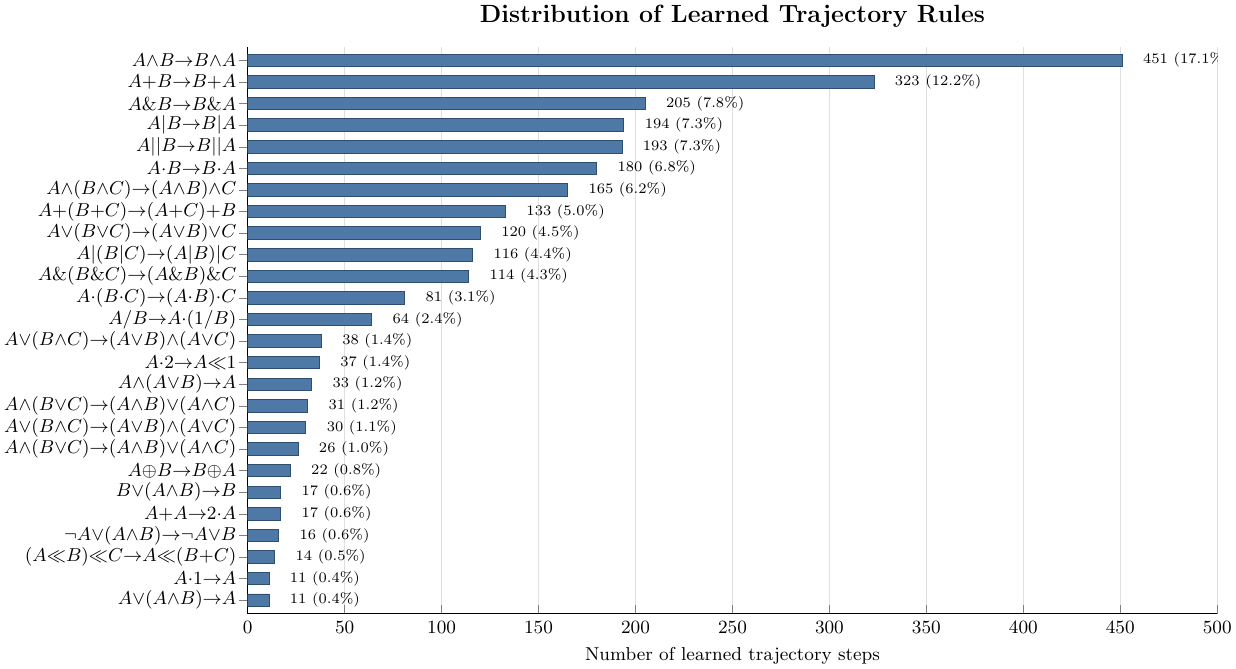}
  \caption{Distribution of rewrite steps selected in the learned optimization trajectories. Structural rewrites appear most frequently because they expose optimization-friendly expression forms for subsequent transformations.}
  \label{fig:learned_trajectory_distribution}\vspace{-15pt}
\end{figure}

Finally, we analyze the distribution of partial rewrite actions learned by ROOT in optimization trajectories, as illustrated in Figure~\ref{fig:learned_trajectory_distribution}. The learned trajectories are dominated by structural rewrites, which reorganize expressions and expose subsequent optimization opportunities. Lower-frequency specialized rewrites further provide algebraic simplifications and implementation-level optimizations, indicating that ROOT combines general structural transformations with targeted high-impact rewrites, forming a layered strategy for RTL optimization.

\section{conclusion}
We present ROOT, a synthesis-guided framework for learning rewrite trajectories for RTL optimization. Unlike prior methods that rely on repeated e-graph exploration or costly synthesis feedback during inference, ROOT extracts trajectories from synthesis-validated designs and learns rewrite-level decision sequences through imitation, reformulating RTL optimization as structured trajectory learning rather than open-ended search. Experiments show that ROOT achieves post-synthesis QoR comparable to the best results found under the evaluated bounded e-graph search budget while reducing runtime by removing repeated candidate generation and synthesis evaluation. In addition, stage-wise training and ablation studies demonstrate that policy inheritance, structural constraints, trajectory ranking, and pattern-aware supervision jointly improve policy stability and accuracy. ROOT shows that synthesis-guided optimization knowledge can be distilled into executable rewrite policies, providing an efficient approach to RTL optimization. All experimental artifacts are available in the repository~\cite{root_artifact}.

\section*{Acknowledgment}
This work was supported by the Frontier Technology Research and Development Program of Jiangsu Province under Grant No. BF2025025.

\bibliographystyle{IEEEtran}
\bibliography{reference}

\end{document}